\documentclass[a4paper,fleqn]{cas-sc}
\usepackage[numbers,sort&compress]{natbib}
\usepackage{graphicx}
\usepackage{fpm-typography}
\usepackage{amsmath,amssymb}
\usepackage{booktabs}
\usepackage[expansion=false]{microtype}
\usepackage{xspace}
\usepackage[section]{placeins}
\usepackage{enumitem}
\usepackage{hyperref}
\allowdisplaybreaks[0]
\hypersetup{
  pdftitle={Quarantine Games on Networks: Beyond Epidemic Establishment},
  pdfauthor={Marco Antonio Amaral},
  pdfsubject={Finite stochastic and network Quarantine Games},
  pdfkeywords={evolutionary game theory, behavioral epidemiology, complex networks, voluntary quarantine, recurrent epidemic waves}
}
\ExplSyntaxOn
\bool_gset_true:N \g_stm_nologo_bool
\ExplSyntaxOff
\begin{document}
\let\WriteBookmarks\relax
\shorttitle{Quarantine Games on Networks: Beyond Epidemic Establishment}
\shortauthors{Amaral}
\title[mode=title]{Quarantine Games on Networks: Beyond Epidemic Establishment}

\author[1]{Marco Antonio Amaral}[orcid=0000-0001-5607-6475]
\cormark[1]
\ead{marco.a.amaral@ufes.br}
\affiliation[1]{organization={Grupo de F\'isica Te\'orica e Computacional (GFTC), Centro Universit\'ario Norte do Esp\'irito Santo (CEUNES), Universidade Federal do Esp\'irito Santo (UFES)},
               addressline={Rodovia BR-101 Norte, km 60, Bairro Litor\^aneo},
               city={S\~ao Mateus},
               postcode={29932-540},
               state={Esp\'irito Santo},
               country={Brazil}}
\cortext[cor1]{Corresponding author.}

\begin{abstract}
Voluntary quarantine can slow transmission enough to weaken the incentive to remain protected. In the original Quarantine Games model, this feedback can produce successive epidemic waves as people adopt and relax protection. Here we ask how it shapes the course of an epidemic beyond establishment, when populations are finite and the pattern of contacts matters. We use continuous-time stochastic simulations of infection, recovery and social imitation in well-mixed populations, spatial lattices and random regular graphs. In a finite population, the last infections can disappear while protection is widespread, or persist long enough for another wave to develop as protection wanes. Even where outbreaks readily take hold, stronger transmission can reduce the average fraction of the population ultimately infected. It can also change which populations experience the larger epidemics. Across several pairs of networks with the same number of contacts per person, mean outbreak size was greater on the lattice at intermediate transmission and greater on the random graph at higher transmission. At fixed transmission, allowing imitation also reversed the observed ordering of mean outbreak size between random graphs of different degrees. Which network fares worse therefore depends on what we measure: a lattice epidemic can reach more people and last longer than its random counterpart, yet have fewer people infected at its peak.
\end{abstract}

\begin{highlights}
\item We extend Quarantine Games to finite populations on lattices and random graphs.
\item Infection can die out in a trough or rebound as voluntary protection relaxes.
\item Even when establishment is likely, stronger transmission can reduce mean reach.
\item At equal degree, which network has greater mean reach can change with transmission.
\item A lattice outbreak can reach more people, last longer and still have a lower peak.
\end{highlights}

\maketitle

\section{Introduction}
During an epidemic, a rise in prevalence can make protective behavior worth its cost. If enough people adopt protection, transmission slows and the incentive that prompted the response can weaken. This feedback is central to models of epidemic games, awareness and behavioral responses on networks \citep{bauch2005,poletti2009,reluga2010,funk2010,fenichel2011,ndeffo2012,wang2015}. Evolutionary game theory provides one way to describe how people respond to these changing incentives by comparing payoffs and imitating one another's strategies. In models of cooperation, the resulting collective behavior depends on whom individuals encounter, how individuals are replaced and how payoffs are assigned \citep{wardil2017,junior2020,amaraloliveira2021}. In epidemic models, the same approach has been used to study strategic protection \citep{satapathi2025} and self-quarantine under social preferences \citep{shi2024} in susceptible--infected--susceptible (SIS) models on networks.

In the original Quarantine Games model \citep{amaral2021}, susceptible and infected individuals can switch between normal behavior and voluntary quarantine while the infection spreads. As prevalence rises, the perceived risk of normal behavior can exceed the cost of protection. Adoption then slows transmission. When prevalence falls, normal behavior can again become attractive and the epidemic can grow anew. This continuous-time coupling already produces successive waves in a deterministic, well-mixed population. Extensions have examined self-learning with delayed information in an SEAIR model \citep{chan2021}, pharmaceutical demand in an SEIR model \citep{nishihata2023} and spatial organization in a lattice SIS model \citep{leeli2025}.

In the original model, the infected fraction can fall arbitrarily close to zero and still grow again. In a finite population the corresponding trough may contain only a few infected individuals. Losing the last of them ends the epidemic even while many susceptible individuals remain. Both early extinction and later fade-out occur in stochastic epidemics \citep{alahakoon2022}. Behavioral responses can affect persistence at low prevalence \citep{fair2024,silva2023}, and stochastic SIR models with behavioral feedback can produce multiple waves \citep{ochab2023}. In Quarantine Games, renewed growth after a trough therefore depends on whether infection survives until protection relaxes.

In a well-mixed population, a surviving infection can pass to any susceptible individual. On a network it can pass only to a neighbor. The arrangement of contacts also determines whose infections enter a local estimate of risk. On a square lattice each individual has four spatial neighbors. A random regular graph (RRG) of degree four, denoted RRG4, gives each individual the same number of contacts in a different arrangement. Local structure and demographic noise have been linked to resurgence under adaptive prevention \citep{silva2023}, and self-quarantine games distinguish responses to local and global information \citep{huang2024}.

We extend Quarantine Games to finite well-mixed populations and fixed networks, compare epidemics with and without imitation, and vary the source and assignment of risk information. With interaction rates normalized by degree, a network on which epidemics reach more people at one transmission rate can have smaller epidemics at another. Even at equal degree, epidemics on a lattice can last longer and reach more people on average than on its random counterpart, yet have a lower mean peak. To relate these outcomes to the onset of spreading, we locate the transmission values at which establishment becomes likely, mean reach is smallest and time-averaged protection is greatest.

\section{Model and methods}
\subsection{Quarantine Games in finite populations and networks}
\begin{figure}[pos=!htbp]
\centering
\includegraphics[width=0.96\textwidth]{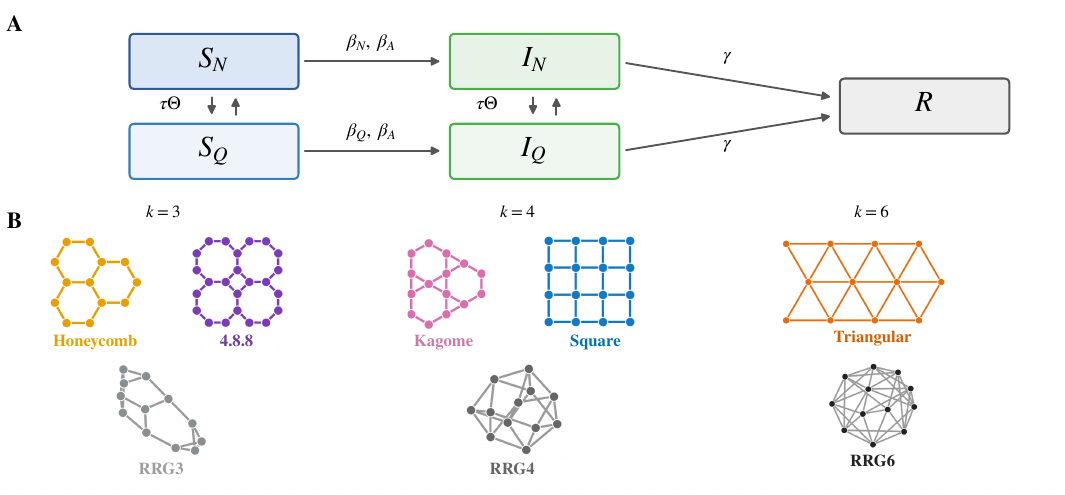}
\caption{Quarantine Games on finite contact networks. \textbf{A}, infection preserves strategy, imitation switches $N/Q$ within the susceptible or infected class, and recovery at rate $\gamma$ takes infected individuals into the absorbing removed state $R$. \textbf{B}, network families paired by contact degree (4.8.8 and honeycomb with RRG3, kagome and square with RRG4, triangular with RRG6).}
\label{fig:framework}
\end{figure}

Individuals belong to one of three epidemic classes: susceptible, infected or removed. Susceptible and infected individuals can each follow either the normal strategy $N$ or the protective strategy $Q$, giving four active states, $S_N$, $S_Q$, $I_N$ and $I_Q$. Recovery takes an infected individual into the fifth state, $R$. Removed individuals remain there, carry no strategy and cannot be reinfected. Protection reduces transmission on existing contacts. In the deterministic model, the total infected fraction is $I=I_N+I_Q$. Figure~\ref{fig:framework} shows the transitions and the networks on which they occur.

The perceived payoff of quarantining is a fixed cost, whereas normal behavior carries a prevalence-dependent perceived disease risk,
\begin{equation}
\pi_Q=-\Omega,\qquad \pi_N=-\delta\,\beta_N I,
\end{equation}
where $\Omega$ is the perceived cost of the protective strategy, $\delta$ sets the strength of perceived disease risk and $\beta_N$ is the transmission intensity associated with normal behavior. Changing $\beta_N$ affects both transmission and perceived disease risk. Strategy comparison follows the Fermi rule
\begin{equation}
\Theta(\pi_i,\pi_j)=\frac{1}{1+\exp[-(\pi_j-\pi_i)/K]},
\label{eq:fermi}
\end{equation}
where $K$ acts as a temperature-like noise parameter: smaller values make imitation more sensitive to payoff differences. Payoff equality gives
\begin{equation}
I^\star=\frac{\Omega}{\delta\beta_N}.
\end{equation}
At $I^\star$ the two strategies have equal perceived payoff. Above it, protection has the higher payoff. A change of strategy still requires an encounter with a different strategy and adoption under the Fermi rule.

The net conversion fluxes from $Q$ to $N$ among susceptible and infected individuals are
\begin{align}
\Phi_S &= S_Q(S_N+I_N)\Theta(\pi_Q,\pi_N)-S_N(S_Q+I_Q)\Theta(\pi_N,\pi_Q),\\
\Phi_I &= I_Q(S_N+I_N)\Theta(\pi_Q,\pi_N)-I_N(S_Q+I_Q)\Theta(\pi_N,\pi_Q).
\end{align}
The rates $\gamma$ and $\tau$ govern recovery and behavioral updating. The deterministic equations are
\begin{align}
\dot S_Q &= -S_Q(\beta_Q I_Q+\beta_A I_N)-\tau\Phi_S,\\
\dot S_N &= -S_N(\beta_N I_N+\beta_A I_Q)+\tau\Phi_S,\\
\dot I_Q &=  S_Q(\beta_Q I_Q+\beta_A I_N)-\gamma I_Q-\tau\Phi_I,\\
\dot I_N &=  S_N(\beta_N I_N+\beta_A I_Q)-\gamma I_N+\tau\Phi_I,\\
\dot R   &= \gamma(I_N+I_Q).
\end{align}
Cross-strategy transmission uses the symmetric interpolation
\begin{equation}
\beta_A=\alpha\beta_N+(1-\alpha)\beta_Q,
\qquad \alpha=1/2,
\label{eq:betaA}
\end{equation}
so $\beta_A$ lies between the same-strategy rates. The original model instead used $\beta_a=a(\beta_N+\beta_Q)/2$ with $a=0.1$ \citep{amaral2021}. We consider $\beta_Q<\beta_N$, so protection lowers transmission.

The deterministic equations describe fractions. In a finite population of size $N_0$, let $X=(S_N,S_Q,I_N,I_Q,R)$ denote the integer counts in the same five states. Each infection, recovery or imitation event changes these counts at an instantaneous rate, its propensity. The payoff now uses the prevalence $(I_N+I_Q)/N_0$. With uniform mixing, the four infection propensities are
\begin{align}
a_{S_N,I_N}&=\beta_N\frac{S_N I_N}{N_0-1},&
a_{S_N,I_Q}&=\beta_A\frac{S_N I_Q}{N_0-1},\\
a_{S_Q,I_N}&=\beta_A\frac{S_Q I_N}{N_0-1},&
a_{S_Q,I_Q}&=\beta_Q\frac{S_Q I_Q}{N_0-1},
\end{align}
and the recovery propensity is $\gamma(I_N+I_Q)$. At rate $\tau$, each susceptible or infected individual samples one of the other $N_0-1$ individuals. A partner with the opposite active strategy can be imitated according to Eq.~\eqref{eq:fermi}. A removed partner induces no switch.

Restricting encounters to a fixed graph gives the network propensities for the same events. A susceptible individual $i$ now encounters one of its $k_i$ neighbors. If $n_{I_N}(i)$ and $n_{I_Q}(i)$ count its infected neighbors using each strategy, its infection propensity is
\begin{align}
a_i^{S_N\rightarrow I_N}&=\frac{\beta_N n_{I_N}(i)+\beta_A n_{I_Q}(i)}{k_i},\\
a_i^{S_Q\rightarrow I_Q}&=\frac{\beta_A n_{I_N}(i)+\beta_Q n_{I_Q}(i)}{k_i}.
\end{align}
The factor $1/k_i$ distributes the interaction intensity over the neighbors, so infection rates depend on the local fractions of infected neighbors in each strategy. Behavioral imitation uses the same contact neighborhood. Writing $n_Q(i)=n_{S_Q}(i)+n_{I_Q}(i)$ and $n_N(i)=n_{S_N}(i)+n_{I_N}(i)$ for active-strategy neighbor counts, the switching rates under population-level risk information are
\begin{align}
a_i^{N\rightarrow Q}&=\tau\Theta(\pi_N,\pi_Q)\frac{n_Q(i)}{k_i},\\
a_i^{Q\rightarrow N}&=\tau\Theta(\pi_Q,\pi_N)\frac{n_N(i)}{k_i}.
\end{align}
With global information, everyone evaluates normal behavior using the population prevalence. With local information, the relevant population for vertex $i$ is its neighborhood $\mathcal B_4(i)$, the set of vertices at graph distances one through four. This excludes $i$ itself. Let $n_{\mathrm{inf}}^{(4)}(i)$ count members of this set in state $I_N$ or $I_Q$. The local prevalence is the fraction
\begin{equation}
I_i^{(4)}=\frac{n_{\mathrm{inf}}^{(4)}(i)}{|\mathcal B_4(i)|}.
\end{equation}
The denominator counts every vertex in the information neighborhood once. Only immediate neighbors transmit infection or serve as partners for imitation. In the reassigned-local control, a fixed permutation assigns the local estimates to vertices. Each estimate continues to track infection around its source, and each recipient keeps its transmission contacts. This changes the relation between a recipient's risk signal and its own surroundings. The data archive calls this the shuffled-local control.

The spatial networks are periodic 4.8.8, honeycomb, kagome, square and triangular lattices. The first two have degree three, the kagome and square lattices degree four, and the triangular lattice degree six; random regular graphs of degree 3, 4 and 6 provide comparisons with the same number of contacts but a random contact arrangement.

\subsection{Simulation and observables}
The infection, recovery and imitation propensities together define a continuous-time Markov process. Gillespie's exact algorithm \citep{gillespie1976,gillespie1977} draws the time and type of the next event from these rates. We follow each epidemic until the infected count reaches zero. The Supplementary Information gives the generator and master equation.

Unless stated otherwise, $\Omega=1$, $\tau=1$, $\gamma=1$, $K=0.1$, $\beta_Q=1$, $\alpha=1/2$, $q_0=0.5$ and $i_0=0.01$. Time is measured in units of $\gamma^{-1}$. Adaptive simulations allow strategy changes through social imitation. In the fixed-strategy control, imitation is disabled while infection and recovery continue. Recovery removes individuals from the active behavioral states, so the protected fraction can still decrease. The accompanying data also identify this as the frozen-strategy control.

We measure how far an epidemic spreads, how high its prevalence rises and how long infection persists. Cumulative reach $R_\infty$ is the fraction ever infected, including the initial infections. An epidemic establishes if this fraction reaches at least 5\%, giving $P_{\mathrm{macro}}=P(R_\infty\ge0.05)$. Supplementary Sec.~5 examines a single initial infection. Peak prevalence $I_{\max}$ is the largest fraction infected at any one time, and duration $T_{\mathrm{epi}}$ is the time to extinction. For recurrence we count robust peaks, including the first. The fraction of realizations with at least $m$ such peaks gives $P(n_p\ge m)$. Peak detection distinguishes sustained waves from small fluctuations.

Active protection $q(t)$ is the fraction in $S_Q$ or $I_Q$. At extinction, $q_f=S_Q(T_{\mathrm{epi}})/N$ measures the protection remaining relative to the entire population, so $q_f\leq1-R_\infty$. To measure protection over the course of an epidemic, we divide $\int_0^{T_{\mathrm{epi}}}q(t)\,dt$ by that realization's duration, then average the resulting ratios.

Unless a subset is specified, means and frequencies include all realizations. Sample sizes range from 16 to 256 epidemic histories per condition and populations from approximately $2^{12}$ to $2^{19}$. Most response curves use $N\simeq2^{15}$. Each spatial ensemble uses one periodic lattice, with the closest compatible size to the nominal population. For RRGs we first average epidemics within each graph and then weight the 4--16 graph means equally. Error bars show pointwise 95\% intervals. Supplementary Table~S1 gives sampling by figure.

\section{Results}
\subsection{Behavioral feedback can suppress infection before renewed growth}
\begin{figure}[pos=!htbp]
\centering
\includegraphics[width=0.98\textwidth]{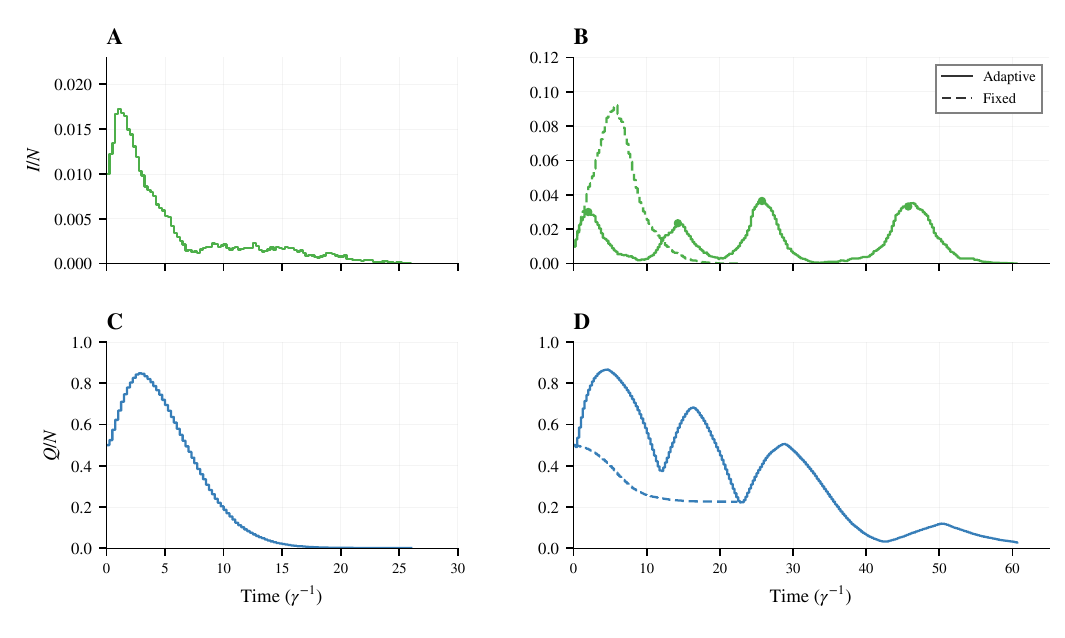}
\caption{Examples of individual outbreaks at $N=2^{14}$. \textbf{A,C}, the square lattice at $(\beta_N,\delta)=(4,25)$, where infection dies out after the first wave. \textbf{B,D}, RRG4 with adaptive (solid) or fixed (dashed) strategies, sharing the graph and initial allocations at $(\beta_N,\delta)=(5,16)$. Upper panels show the infected fraction $I/N$ in green; lower panels show the active protected fraction $Q/N$ in blue.}
\label{fig:temporal_mechanism}
\end{figure}

As people adopt quarantine and prevalence falls, the last infections may disappear before protection relaxes. In the square-lattice outbreak in Fig.~\ref{fig:temporal_mechanism}A,C, protection rises after the epidemic establishes and infection dies out in the ensuing trough. In the RRG4 example, at a different transmission intensity and perceived-risk strength, infection persists as protection wanes (B,D). With imitation this outbreak has four distinct peaks. With the same graph and initial allocation but fixed strategies, it has a single, higher peak.

\FloatBarrier

\subsection{Establishment, epidemic reach and recurrence}
\begin{figure}[pos=!htbp]
\centering
\includegraphics[width=1.00\textwidth]{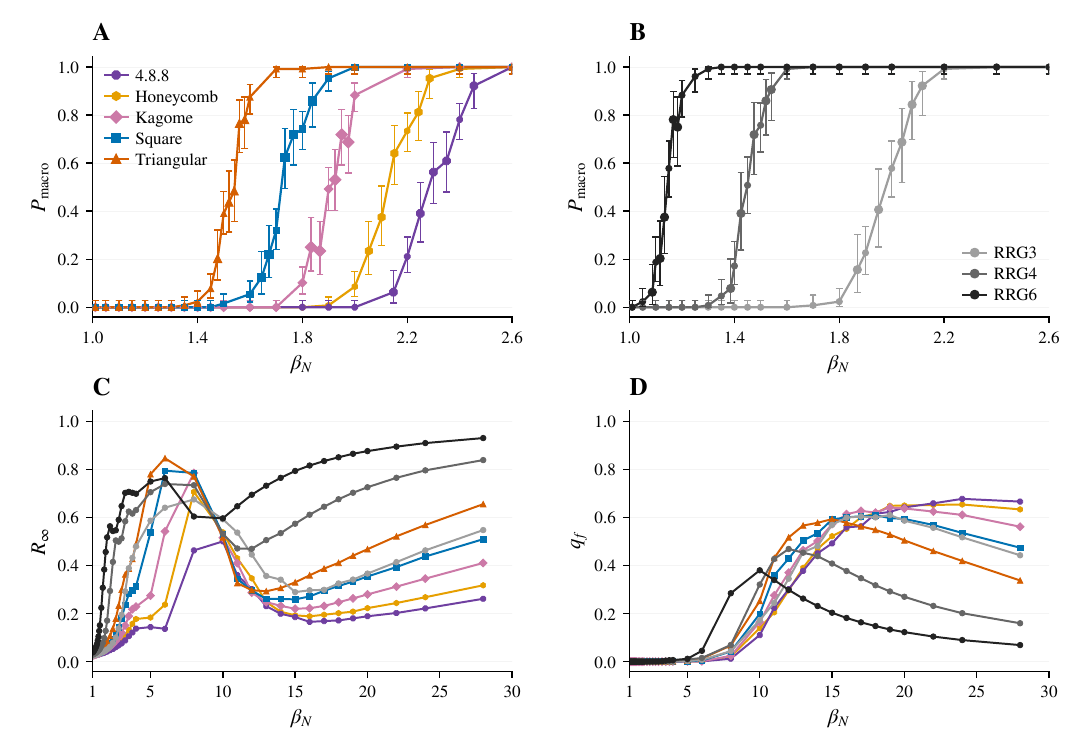}
\caption{Establishment and epidemic response near $N=2^{15}$, with $\delta=10$. \textbf{A,B}, probability $P_{\mathrm{macro}}=P(R_\infty\geq0.05)$ on spatial lattices and RRGs, respectively. \textbf{C,D}, mean cumulative reach and mean active protection at extinction, averaged over all outbreaks. Mean reach can fall as transmission increases even after establishment becomes likely.}
\label{fig:manifesto}
\end{figure}

Stronger transmission initially makes it more likely that an epidemic will reach 5\% of the population. This rise in establishment probability occurs at lower $\beta_N$ on networks with more neighbors, both among spatial lattices and among RRGs (Fig.~\ref{fig:manifesto}A,B). Once establishment is likely, the number ultimately infected can still fall as transmission increases. At $\delta=10$, mean reach first rises, falls to a minimum and then rises again (C). The change is large enough to reverse a network ordering. In the RRG ensembles at $N=2^{15}$, RRG6 has greater mean reach than RRG4 at $\beta_N=4$, but smaller mean reach at $\beta_N=8$. Increasing $\beta_N$ raises both transmission intensity and the perceived risk of normal behavior.

The fraction still protected at extinction rises as reach declines, then eventually falls as reach grows again (Fig.~\ref{fig:manifesto}D). Its maximum can occur at a different transmission value from the minimum in reach. Terminal protection counts protected survivors as a fraction of the entire population, so it depends on how many people escape infection as well as on their behavior.

\FloatBarrier

\begin{figure}[pos=!htbp]
\centering
\includegraphics[width=0.98\textwidth]{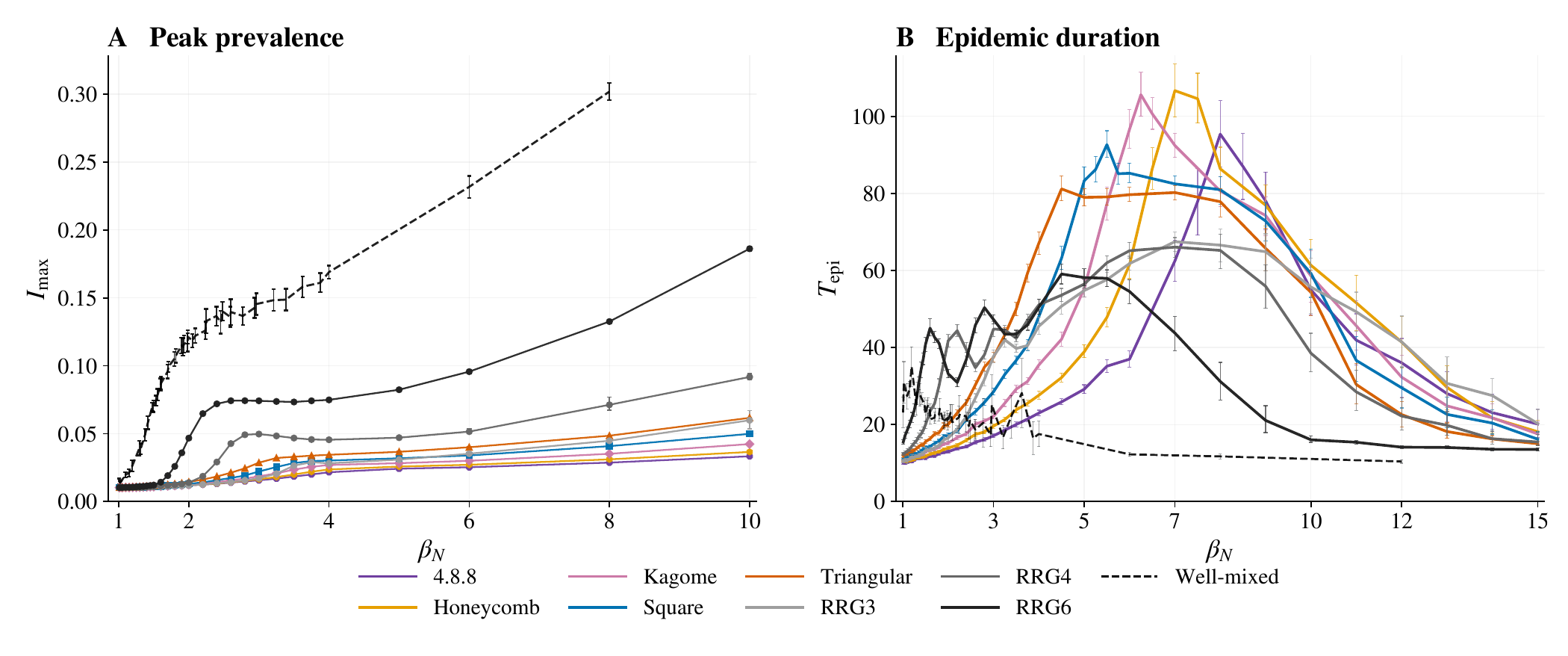}
\caption{Mean peak prevalence $I_{\max}$ (\textbf{A}, $\beta_N\leq10$) and mean time to extinction $T_{\mathrm{epi}}$ (\textbf{B}, $\beta_N\leq15$) at $\delta=10$. The contact networks have populations near $2^{15}$. Dashed curves show the finite well-mixed reference for qualitative comparison.}
\label{fig:formalism}
\end{figure}

A higher peak does not always imply a longer epidemic. Mean peak prevalence, obtained by taking the maximum within each history before averaging, generally increases with transmission at $\delta=10$ (Fig.~\ref{fig:formalism}A). Some RRG curves have a shallow early maximum or shoulder. On these networks mean duration reaches its maximum at higher transmission (B), beyond which the peak can rise while the epidemic ends sooner. Contact geometry separates the two measures as well. At $\beta_N=8$, each of the five lattices has a lower mean peak and a longer mean duration than its degree-matched RRG. On the triangular lattice, the mean peak is less than half that on RRG6 and mean duration is more than twice as long.

\FloatBarrier

\begin{figure}[pos=!htbp]
\centering
\includegraphics[width=0.94\textwidth]{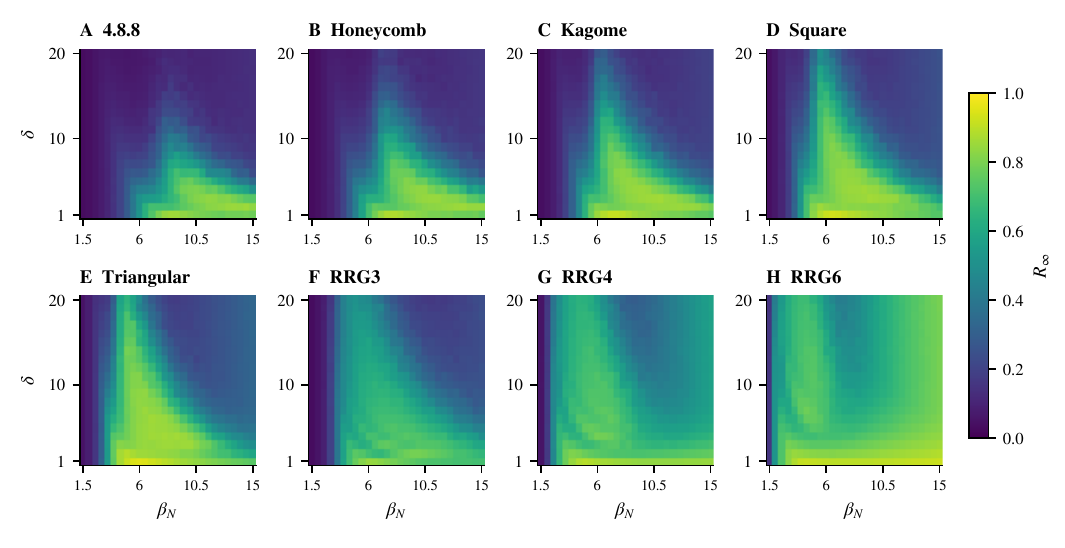}\\[-0.2em]
\includegraphics[width=0.94\textwidth]{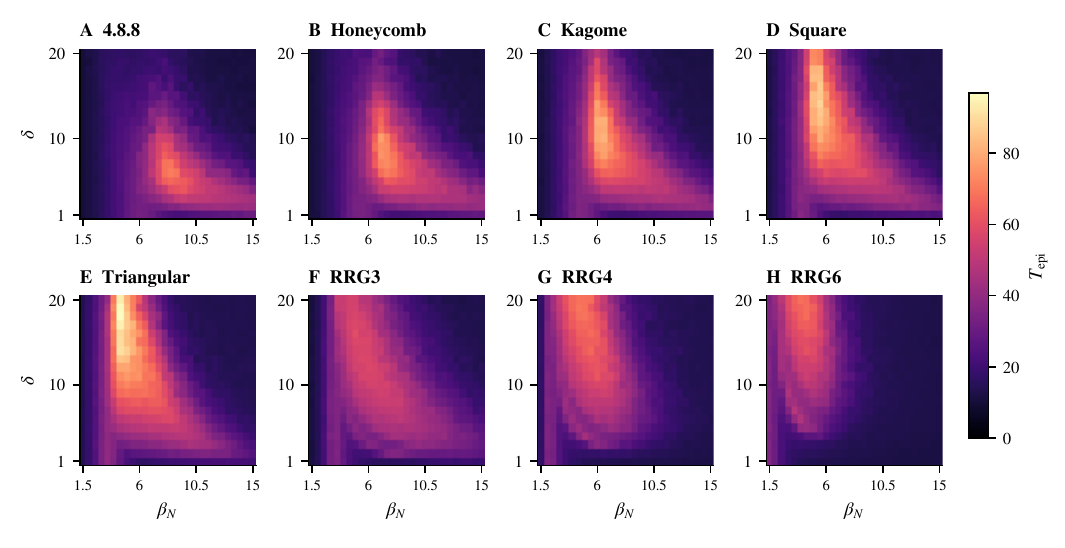}
\caption{Mean cumulative reach $R_\infty$ (top) and duration $T_{\mathrm{epi}}$ (bottom) near $N=2^{14}$. Panels A--H are the 4.8.8, honeycomb, kagome, square and triangular lattices, followed by RRG3, RRG4 and RRG6. The longest epidemics occupy only part of the region with high reach.}
\label{fig:heatmap_burden_duration}
\end{figure}

A large final reach can accumulate slowly or over a short interval of rapid spread. At low $\delta$, reach stays high over a broad range of $\beta_N$ (Fig.~\ref{fig:heatmap_burden_duration}). As perceived risk strengthens, high reach becomes concentrated at intermediate transmission, forming a roughly wedge-shaped region on several lattices. A cut across the square-lattice wedge passes through a maximum in reach, a trough and a subsequent rise. Increasing $\delta$ deepens the decline. The RRGs also show an initial rise and an intermediate decline, but reach on RRG4 and RRG6 rises substantially again near the high-transmission edge.

The longest epidemics occupy only part of the high-reach region. On the lattices, the band of long mean duration tends to follow its boundary. On RRG4 and RRG6, reach remains substantial at larger $\beta_N$ after mean duration has fallen. Thus even at the same perceived-risk strength, moving along the transmission axis can change the relation between reach and duration.

\FloatBarrier

\begin{figure}[pos=!htbp]
\centering
\includegraphics[width=0.94\textwidth]{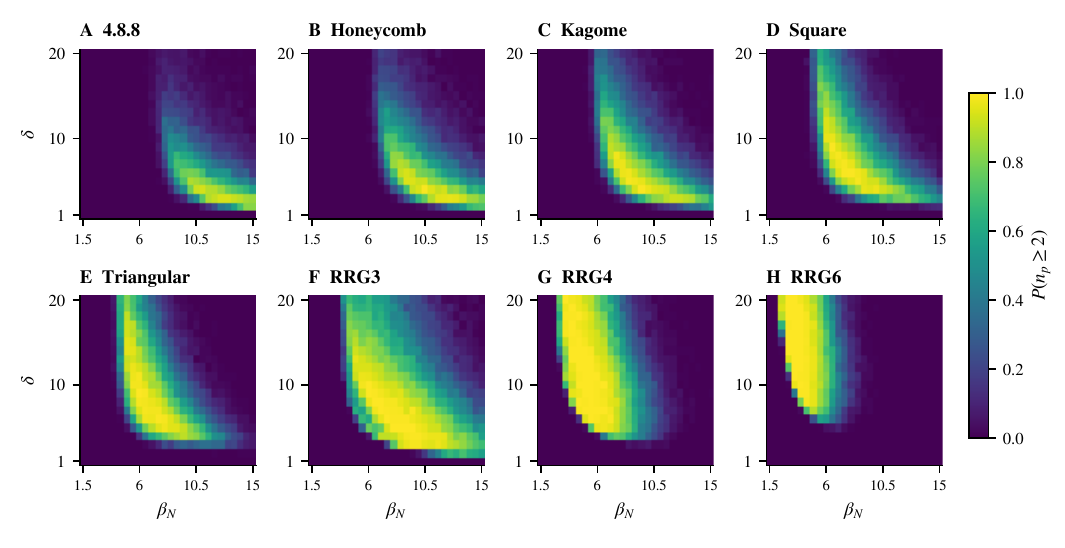}
\caption{Probability $P(n_p\geq2)$ of at least two robust infection peaks near $N=2^{14}$. Panels A--H identify the 4.8.8, honeycomb, kagome, square and triangular lattices, RRG3, RRG4 and RRG6. Frequent recurrence partly overlaps the long-duration regions of Fig.~\ref{fig:heatmap_burden_duration}, while the largest reaches occur outside the recurrent bands.}
\label{fig:heatmap_recurrence}
\end{figure}

A long epidemic may consist of one broad wave or several distinct waves. To distinguish them, we measure the fraction of outbreaks with a second peak across the same range of transmission and perceived risk (Fig.~\ref{fig:heatmap_recurrence}). When perceived risk is weak, mean reach can be high even where we observed no second wave. Second waves become common in bands that overlap only part of the region of long epidemics. They are most frequent at different conditions from those that maximize mean duration.

RRG3 has the broadest region with observed recurrence, including low second-wave probabilities at its edges. Other networks approach unit probability over narrower regions. Supplementary Fig.~S1 gives the mean peak count on the same grid.

\FloatBarrier

\subsection{Transmission scales and behavioral feedback}
\begin{figure}[pos=!htbp]
\centering
\includegraphics[width=0.98\textwidth]{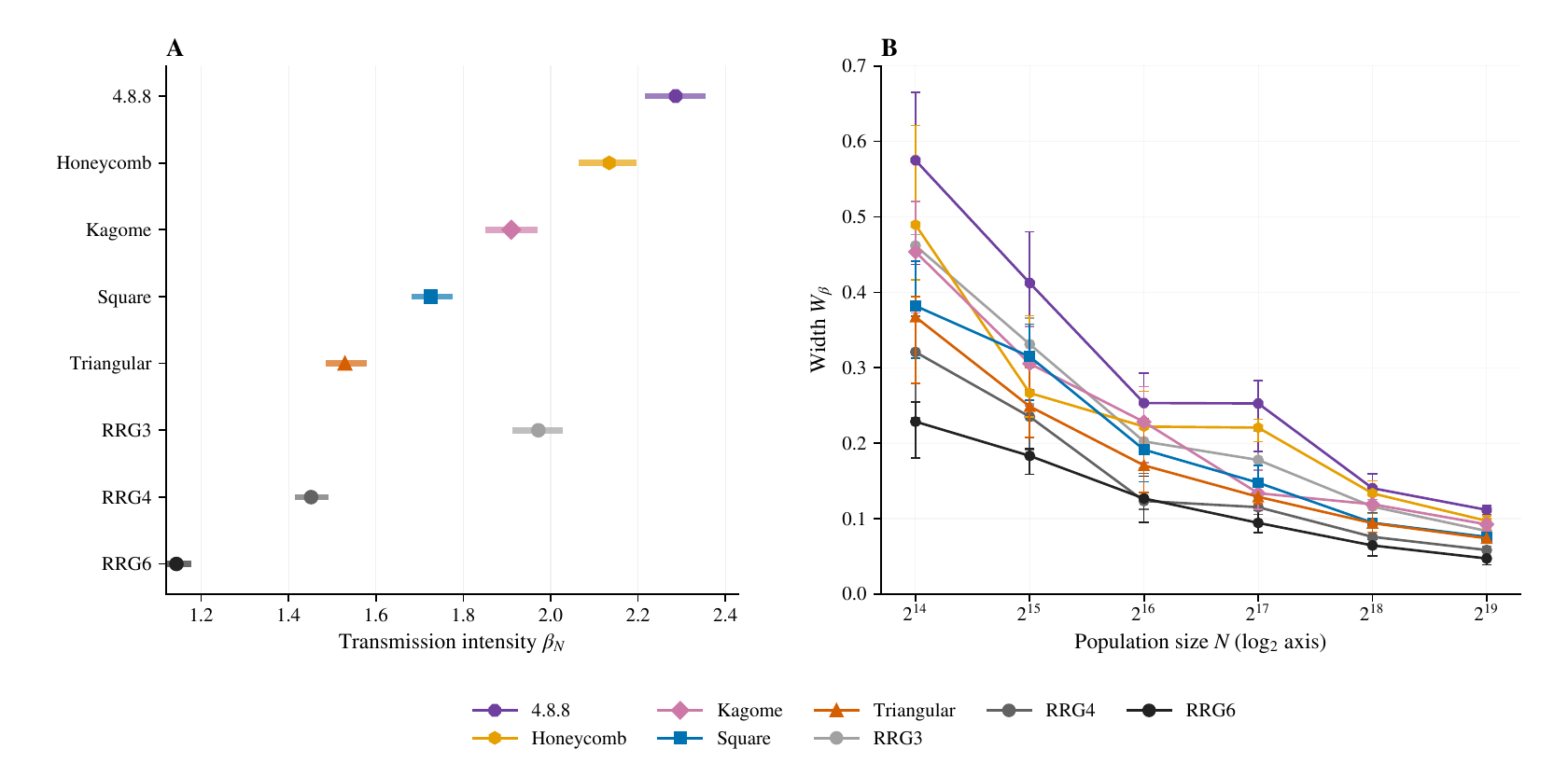}
\caption{Establishment crossover, defined by $P_{\mathrm{macro}}=P(R_\infty\geq0.05)$. \textbf{A}, transmission ranges $[\beta_{05},\beta_{95}]$ from 5\% to 95\% establishment and midpoints $\beta_{50}$ near $N=2^{18}$. Horizontal spans describe the crossover range, separately from estimation uncertainty. \textbf{B}, width $W_\beta=\beta_{95}-\beta_{05}$ versus population size up to $N\simeq2^{19}$. Smaller widths indicate a more abrupt rise in establishment probability.}
\label{fig:firstcliff}
\end{figure}

The rise in establishment probability becomes steeper as population size increases. We measure its width between $\beta_{05}$ and $\beta_{95}$, the transmission values at which $P_{\mathrm{macro}}$ reaches 5\% and 95\% (Figs.~\ref{fig:manifesto}A,B and~\ref{fig:firstcliff}). All eight networks show an overall narrowing across the sizes studied.

Near $N=2^{19}$ the crossover is about 20--28\% narrower than near $2^{18}$, while each midpoint $\beta_{50}$ shifts by less than 0.21\%. At the largest size every spatial lattice has a higher midpoint and a wider crossover than its degree-matched RRG. This comparison measures finite-size sharpening and leaves the infinite-population limit open.

\FloatBarrier

\begin{figure}[pos=!htbp]
\centering
\includegraphics[width=0.98\textwidth]{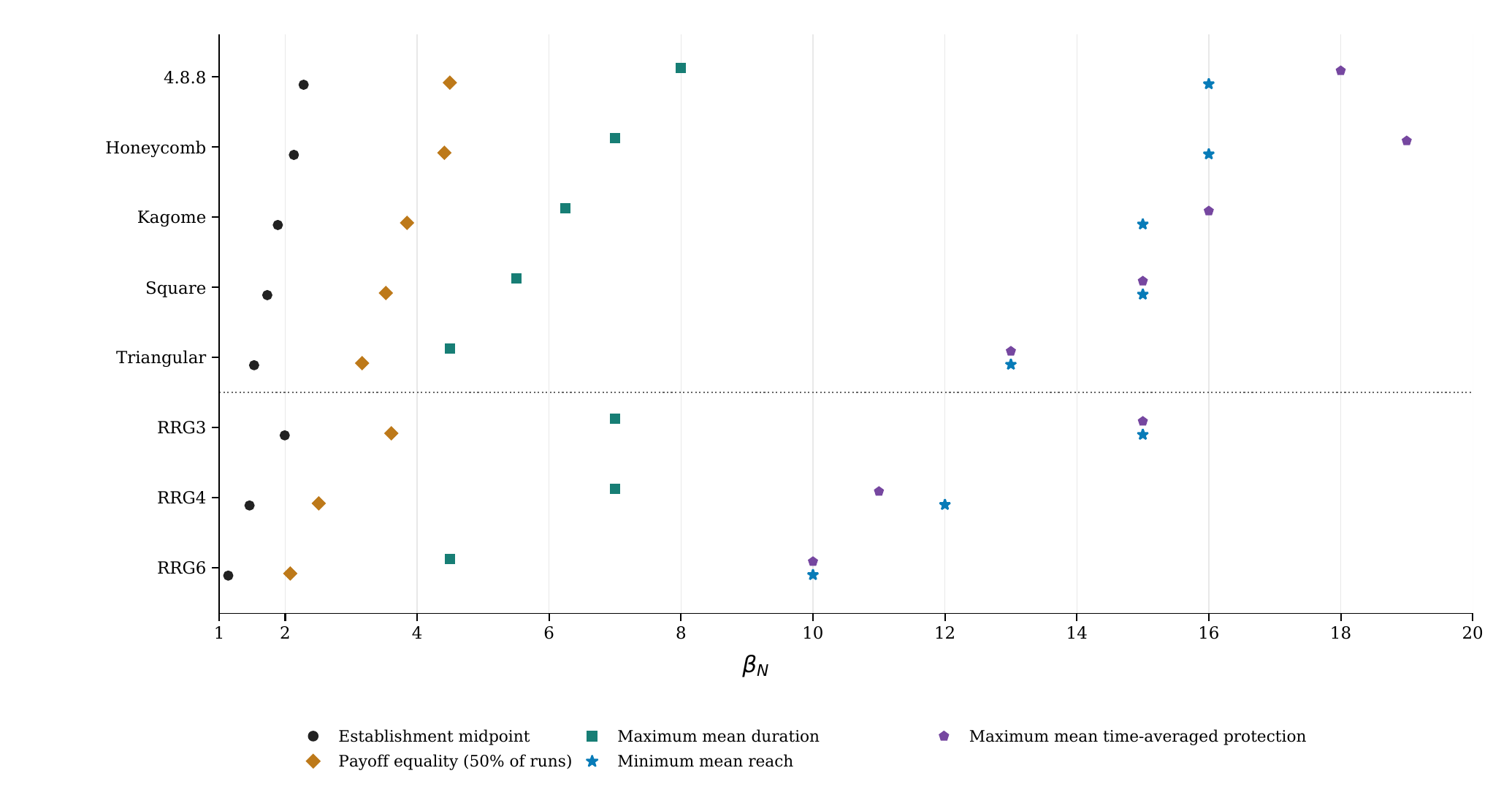}
\caption{Characteristic transmission values near $N=2^{15}$ and $\delta=10$. The two leftmost symbols locate the 50\% crossings for epidemic establishment and for reaching the prevalence of equal payoffs. The other three locate extrema of averages over all epidemics. Duration is maximized over $4\leq\beta_N\leq10$, and reach and time-averaged protection are minimized and maximized, respectively, over $8\leq\beta_N\leq40$. Symbols show point estimates.}
\label{fig:landmarks}
\end{figure}

Establishment becomes likely at lower transmission than the maximum in time-averaged protection. To locate the two on the same transmission axis, we first identify the values where half the epidemics establish and where half reach the prevalence $I^\star=\Omega/(\delta\beta_N)$ of equal perceived payoffs (Fig.~\ref{fig:landmarks}). We then locate the maximum in mean duration and, in the post-establishment range, the minimum in mean reach and the maximum in time-averaged protection. Each mean includes all epidemics at that transmission value.

On all eight networks, establishment becomes likely at a lower transmission intensity than that at which half the outbreaks reach the prevalence of equal payoffs. The estimated maximum in mean duration occurs at a higher transmission intensity still, followed by the minimum in mean reach. Time-averaged protection is greatest near the reach minimum, although the two extrema can occur at different transmission values. Each lattice reaches establishment, payoff equality, minimum reach and maximum protection at higher $\beta_N$ than its degree-matched RRG. The shift between lattice and RRG is larger for payoff equality than for establishment in every pair. Duration maxima have no common spatial--RRG ordering. Which network has greater reach at any particular transmission also depends on the shapes and amplitudes of the curves (Figs.~\ref{fig:manifesto}C and~\ref{fig:geometry}).

\FloatBarrier

\begin{figure}[pos=!htbp]
\centering
\includegraphics[width=0.98\textwidth]{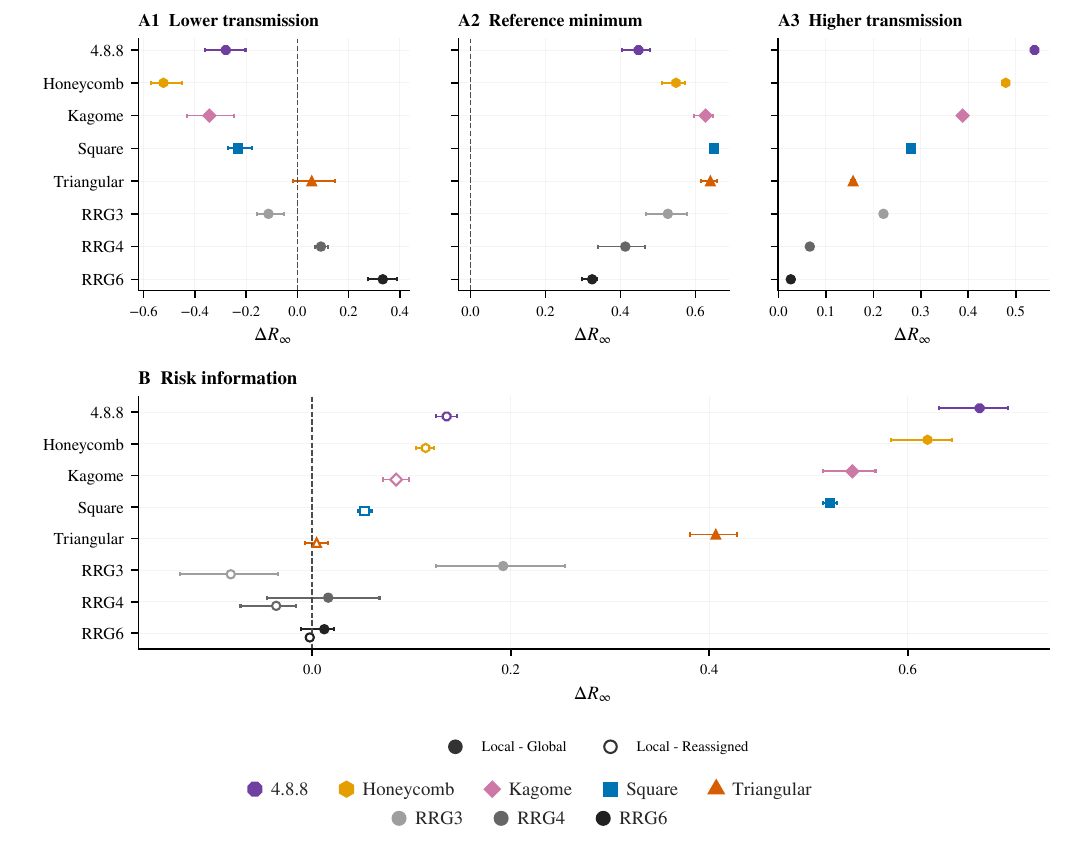}
\caption{Effects of imitation and risk information on mean epidemic reach at $\delta=10$. \textbf{A1--A3}, mean reach with strategies fixed minus mean reach with imitation. A1 and A3 use $\beta_N=8$ and $\beta_N=40$. In A2 both treatments use the transmission intensity where mean reach with imitation and global information is lowest over $8\leq\beta_N\leq40$, averaging over all epidemics. \textbf{B}, at the same transmission intensity as A2 for each network, local minus global information (filled) and local minus reassigned local information (open). Positive differences indicate greater mean reach in the first condition.}
\label{fig:interventions}
\end{figure}

To test how much imitation contributes to the reduction in mean reach, we compare outbreaks in 32 pairs per network and condition (Fig.~\ref{fig:interventions}A). Both outbreaks in a pair start on the same graph with the same initial allocation and transmission intensity. In one, people can imitate each other. In the other, they keep their initial strategies. We compare every network at $\beta_N=8$ and $\beta_N=40$, and also where its mean reach is lowest over $8\leq\beta_N\leq40$ with imitation and global information. A positive difference in reach (fixed minus adaptive) means that imitation reduces mean reach.

On the square lattice, imitation increases mean reach at $\beta_N=8$ and reduces it where the adaptive curve reaches its minimum. All eight networks show a reduction at their own minima. Among the random regular graphs, RRG6 shows the largest reduction at $\beta_N=8$ and $\delta=10$. Imitation reduces mean reach on RRG4 as well. With strategies fixed, RRG6 had the larger mean reach of the two. When people could imitate, the larger mean was on RRG4 (Supplementary Sec.~3). At $\beta_N=40$, imitation reduces mean reach on all three random regular networks, most on RRG3 and least on RRG6.

When people can change strategy, whose infections they observe also matters. We compare population-wide prevalence, prevalence within four graph steps, and those same local estimates reassigned across the network by a fixed permutation (Fig.~\ref{fig:interventions}B). All three conditions allow imitation and use the same transmission contacts. For each network we use the transmission intensity where its mean reach was lowest with global information. On the square lattice ($\beta_N=15$), using local information increases mean reach relative to global information. On RRG4 ($\beta_N=12$), the interval for that difference includes zero. Redistributing the local estimates, compared with observing one's own neighborhood, reduces mean reach on the square lattice and increases it on RRG4.

\FloatBarrier

\subsection{Epidemic reach and recurrence across networks}
\begin{figure}[pos=!htbp]
\centering
\includegraphics[width=0.98\textwidth]{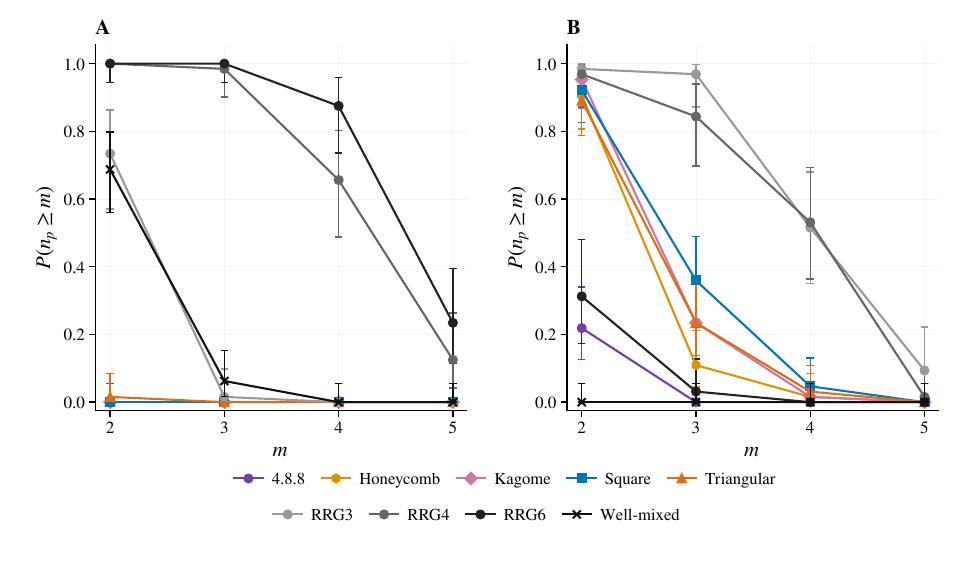}
\caption{Fraction of all epidemic histories with at least $m$ peaks, counting the first, near $N=2^{15}$. \textbf{A}, $(\beta_N,\delta)=(4,25)$. \textbf{B}, $(8,10)$. Each estimate uses 64 histories and the primary peak detector with zero padding (Supplementary Sec.~1.4).}
\label{fig:recurrence_order}
\end{figure}

The ordering of mean reach can change even when imitation is enabled throughout a transmission sweep, as it does for RRG4 and RRG6 in Fig.~\ref{fig:manifesto}C. Recurrence gives a different way to compare networks. Counting how many epidemics reach a second, third or later peak distinguishes an isolated resurgence from a sequence of waves (Fig.~\ref{fig:recurrence_order}). In regime A, $(\beta_N,\delta)=(4,25)$, a second peak is rare on the lattices, yet 56 of 64 histories on RRG6 reach a fourth peak.

\FloatBarrier

In regime B, $(\beta_N,\delta)=(8,10)$, second peaks are frequent on the honeycomb, kagome, square and triangular lattices, but few of these epidemics reach a fourth peak. About half the histories on RRG3 and RRG4 reach four peaks, compared with none on RRG6. Even the ordering for a second peak reverses at equal degree. With the primary detector, at least two peaks occur in 1 of 64 triangular-lattice histories and all 64 RRG6 histories in regime A. In regime B the corresponding counts are 57 and 20. Transmission and perceived-risk strength both change between the regimes.

\begin{figure}[pos=!htbp]
\centering
\includegraphics[width=0.98\textwidth]{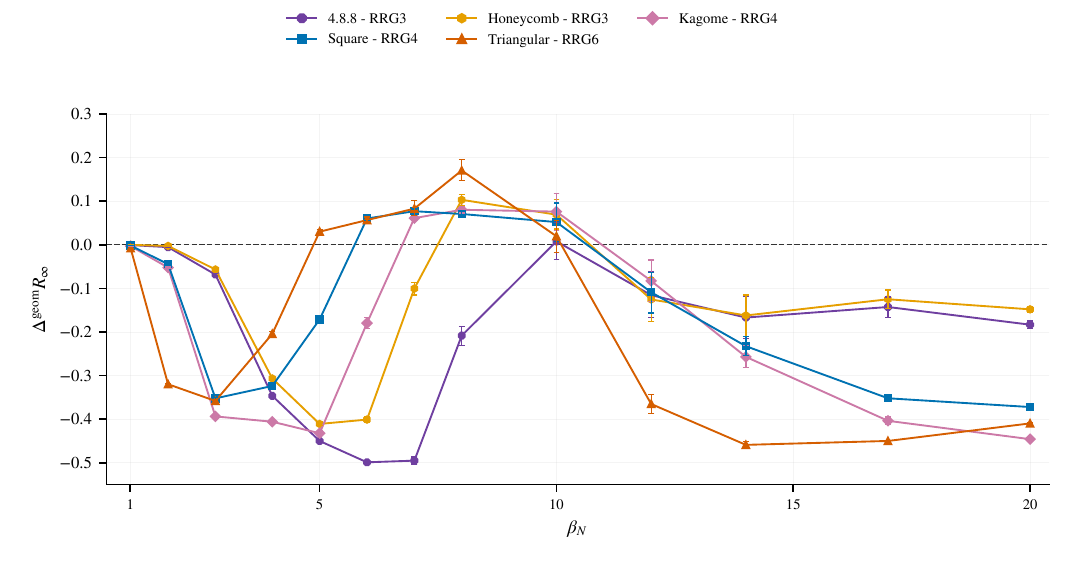}
\caption{Spatial-minus-RRG difference in mean cumulative reach, $\Delta^{\mathrm{geom}}R_\infty=\langle R_\infty\rangle_{\mathrm{spatial}}-\langle R_\infty\rangle_{\mathrm{RRG}}$, at equal degree, $N\simeq2^{16}$ and $\delta=10$. Positive values indicate greater reach on the spatial lattice. Bars give pointwise 95\% intervals.}
\label{fig:geometry}
\end{figure}

Even at equal degree and fixed perceived-risk strength, the larger epidemic can shift from the lattice to the random graph as transmission increases (Fig.~\ref{fig:geometry}). At $\delta=10$ and $\beta_N=8$, mean reach is greater on the honeycomb, kagome, square and triangular lattices than on their random counterparts. The pointwise 95\% intervals for these four differences lie above zero. Only the 4.8.8 lattice has smaller mean reach. At $\beta_N=10$, the means are higher on all five lattices, although the intervals for the 4.8.8 and triangular contrasts include zero. At $\beta_N=12$, all five lattice-minus-RRG intervals lie below zero. These changes of order are consistent with the nonmonotonic reach curves in Fig.~\ref{fig:manifesto}C.

\FloatBarrier

The ordering also depends on which feature of the epidemic is compared. In a separate ensemble near $N=2^{14}$, Supplementary Fig.~S5 follows reach, duration and peak prevalence as transmission and perceived risk vary. At $(\beta_N,\delta)=(6,8)$, the triangular lattice has a larger mean reach and a longer mean duration than RRG6, yet its mean peak prevalence is less than half as high.

\section{Discussion and conclusions}
When quarantine is voluntary, the network with the larger epidemic at one transmission intensity can have the smaller epidemic at another. At fixed sensitivity to infection risk, outbreaks reached more people on average on four of the five spatial lattices than on their degree-matched random graphs at intermediate transmission. At higher transmission, mean reach was greater on the random graph in every pair. We also observed a reversal between two random regular graphs of different degrees as transmission increased with imitation active throughout. Even with interaction rates normalized by degree, more contacts per person generally shifted establishment, minimum reach and maximum time-averaged protection toward lower transmission intensities. An epidemic that establishes more readily on one network can therefore still reach fewer people there on average.

The finite-population dynamics retain the feedback that allows renewed growth in deterministic Quarantine Games. After protection suppresses transmission, the incentive to remain protected can weaken \citep{amaral2021}. In a finite population, however, even an established epidemic can lose its last infection in the intervening trough. If infection persists until people relax quarantine, another wave can follow. When people kept their initial strategies, we observed no distinct second wave (Supplementary Sec.~1.4). This links the timing of epidemic fade-out \citep{alahakoon2022} to the effects of behavior on persistence \citep{fair2024,silva2023}. Stochastic behavioral models and models with delayed information \citep{ochab2023,mahmud2025}, data-calibrated dynamics \citep{frimpong2026} and SIR models with imitation \citep{mendonca2024} also produce waves. Recurrence here is transient because recovery is permanent and zero infection is absorbing.

Social imitation could reverse the ordering even when transmission and sensitivity to risk were held fixed. Of the two random regular graphs, the one with more contacts per person had the greater mean reach when people kept their initial strategies. Imitation reduced mean reach on both graphs, but the reduction was larger on the higher-degree graph. In our sample, the lower-degree graph then had the greater mean reach.

Contact structure also mattered for recurrence. A second wave was more frequent on the random regular graph than on the triangular lattice of the same degree when transmission was lower and people were more sensitive to infection risk. At higher transmission and lower risk sensitivity, a second wave was more frequent on the lattice. Both parameters changed together. Which features of the contact structure account for this reversal remains an open question. This comparison extends earlier work on resurgence under adaptive prevention \citep{silva2023}.

Local and population-wide prevalence can give individuals different incentives to protect themselves \citep{huang2024}. For each network we fixed transmission where mean reach was lowest with population-wide information. Redistributing the same local risk estimates across individuals reduced mean reach on the square lattice and increased it on its degree-matched random graph, even though each person kept the same contacts. Related evolutionary models have considered imposed quarantine \citep{khan2022}, mask use \citep{tori2022} and testing \citep{khatun2026}. In the present model, both the course of the epidemic and the neighborhood from which people learn about risk can shape their incentive to protect themselves.

The peak of infection motivated voluntary quarantine in the original model \citep{amaral2021}. Stronger transmission can raise the peak while shortening an epidemic, or reduce mean reach after establishment is already likely. Whether these relations persist on heterogeneous or changing contact networks remains open. Among the regular networks studied here, transmission and social imitation can each change which network has the greater mean reach. Even within one regime, peak prevalence and final reach can rank the same networks differently. In the triangular-lattice example, outbreaks last longer and reach more people on average than on its degree-matched random graph, yet their mean peak prevalence is less than half as high.

\section*{Data and code availability}
The simulation code, measured data and figure materials are archived on Zenodo \citep{amaral2026code}. The archive contains the 17 vector files used in the article and supplement, a figure index and scripts for redrawing Figs.~10, 11 and S5 from the measured data. The simulation and analysis code for this version is also available in the Quarantine Games repository on GitHub \citep{amaralqgsoftware2026}. Original software and software documentation are available under the MIT license, and original data, tables and figures under CC BY 4.0.

\section*{CRediT authorship contribution statement}
\textbf{Marco Antonio Amaral}: Conceptualization, Methodology, Investigation, Formal analysis, Software, Validation, Data curation, Visualization, Writing - original draft, Writing - review \& editing.

\section*{Funding}
This research did not receive any specific grant from funding agencies in the public, commercial, or not-for-profit sectors.

\section*{Declaration of competing interest}
The author declares no competing interests.

\section*{Declaration of generative AI and AI-assisted technologies in the manuscript preparation process}
The author used OpenAI ChatGPT and Codex for writing and editing, literature organization, code preparation and review, data analysis support and figure preparation. Research planning and review followed the researcher-directed Full Paper Machinist method \citep{amaralfpm2026}. The author reviewed the outputs and takes responsibility for the content of the publication.

\end{document}


\let\WriteBookmarks\relax
\shorttitle{Supplementary Information: Quarantine Games on Networks}
\shortauthors{Amaral}
\title[mode=title]{Supplementary Information: Quarantine Games on Networks: Beyond Epidemic Establishment}

\author[1]{Marco Antonio Amaral}[orcid=0000-0001-5607-6475]
\cormark[1]
\ead{marco.a.amaral@ufes.br}
\affiliation[1]{organization={Grupo de F\'isica Te\'orica e Computacional (GFTC), Centro Universit\'ario Norte do Esp\'irito Santo (CEUNES), Universidade Federal do Esp\'irito Santo (UFES)},
               city={S\~ao Mateus},
               state={Esp\'irito Santo},
               country={Brazil}}
\cortext[cor1]{Corresponding author.}

\begin{abstract}
This supplement gives the stochastic process, sampling design and uncertainty estimates used in the article. It follows recurrent epidemics beyond the second peak, compares behavioral and information controls, and examines sensitivity to population size, initial infection and peak detection. For degree-matched networks it also compares mean reach, duration and peak prevalence across transmission and perceived risk.
\end{abstract}
\maketitle

\section{Supplementary methods}
\label{sec:methods}
\subsection{Process and observables}
The rates in the main text specify the events in a continuous-time Markov process, simulated with Gillespie's exact algorithm \citep{gillespie1976,gillespie1977}. In a well-mixed population, $X$ records the counts in the four active states and the absorbing removed state $R$. On a fixed network it records the state of each vertex. An event $e$ occurs at rate $a_e(X)$ and changes the state by $\nu_e$. The generator and master equation are
\begin{equation}
\mathcal L f(X)=\sum_e a_e(X)\left[f(X+\nu_e)-f(X)\right],
\end{equation}
\begin{equation}
\frac{\partial P(X,t)}{\partial t}=\sum_e\left[a_e(X-\nu_e)P(X-\nu_e,t)-a_e(X)P(X,t)\right].
\end{equation}
Waiting times are exponential with rate $a_0=\sum_e a_e$, and event $e$ is selected with probability $a_e/a_0$. Epidemics are recorded until the infected count reaches zero. This stopping time defines the epidemic endpoint, not a subsequent social equilibrium.

Population fractions use the actual population $N$. Network infection and imitation rates are normalized by degree; well-mixed interactions use $N_0-1$ possible partners. For $Y=S$ or $I$, the well-mixed switching propensity from $Y_N$ to $Y_Q$ is $\tau Y_N(S_Q+I_Q)\Theta(\pi_N,\pi_Q)/(N_0-1)$, with reverse propensity $\tau Y_Q(S_N+I_N)\Theta(\pi_Q,\pi_N)/(N_0-1)$. Mixed contacts use $\beta_A=(\beta_N+\beta_Q)/2$, rather than the additional factor 0.1 of the original deterministic model \citep{amaral2021}.

The standard parameters are those of the main Methods. Unless a subset is specified, means and frequencies include all realizations. At extinction, terminal protection is $q_f=S_Q(T_{\rm epi})/N$. For time-averaged protection, we divide $\int_0^{T_{\rm epi}}q(t)\,dt$ by each realization's duration before averaging.

With strategies fixed, infection and recovery continue. Active protection can therefore decrease as protected individuals enter $R$. For local information, a vertex uses the fraction infected among all vertices at graph distances one through four, excluding itself. In the reassigned condition a fixed permutation changes which vertex receives each evolving estimate, while transmission contacts stay fixed. The archive calls these controls \emph{frozen} and \emph{shuffled local}.

\subsection{Sampling}
Table~\ref{tab:sampling} identifies the population and the number of independent graphs and epidemic histories used in the main figures. Spatial simulations condition on one periodic graph per topology and size. For RRGs we average epidemics within each graph and weight graph means equally. Matched controls share the graph, initial allocations and random seeds. Sections~1.3 and 1.4 explain how these samples enter the uncertainty estimates and recurrence counts.
\begin{table}[pos=!htbp]
\centering\small
\caption{Main-figure sampling per parameter condition. $n$ counts epidemic realizations and $G$ counts RRG graphs; spatial ensembles use one fixed graph. Different rows need not use the same realizations.}
\label{tab:sampling}
\begin{tabular}{p{0.28\textwidth}p{0.17\textwidth}p{0.45\textwidth}}
\toprule
Main figure or sample & $n$ & RRG design / population\\
\midrule
3A,B, initial coordinates & 128 & $G=8$, 16 per graph\\
3A,B, additional coordinates & 64 & $G=8$, 8 per graph; distinct graph sets\\
3C,D and networks in 4 & 128 & $G=8$, 16 per graph; $N\simeq2^{15}$\\
4B, 40 additional conditions & 128 & $G=8$, 16 per graph; $N\simeq2^{15}$\\
4, finite well-mixed & 16 & $N=2^{12}$\\
5--6, maps & 128 or 256 & $G=16$, 8 or 16 per graph; $N\simeq2^{14}$\\
7A & 256 & $G=8$, 32 per graph; $N\simeq2^{18}$\\
7B through $N\simeq2^{17}$ & 64 & $G=4$, 16 per graph\\
7B near $N\simeq2^{18}$ & 256 & $G=8$, 32 per graph\\
7B near $N\simeq2^{19}$ & 256 & $G=8$, 32 per graph; nine transmission values per topology\\
8, establishment & 64 & Separate ensembles near $N\simeq2^{15}$\\
8, each other landmark & 128 & Separate ensembles near $N\simeq2^{15}$\\
9, matched controls & 32 pairs & $G=8$, 4 pairs per graph\\
10, each regime & 64 & $G=8$, 8 per graph; $N\simeq2^{15}$\\
11, reach contrasts & 256 & $G=16$, 16 per graph; $N=66{,}240$\\
\bottomrule
\end{tabular}
\end{table}

For network Figs.~3--4 and 10, populations are 33,120 (4.8.8), 33,124 (honeycomb), 32,760 (kagome), 32,761 (square and triangular) and 32,768 (RRGs). The finite well-mixed reference in Fig.~10 uses 32,768 individuals. The two Fig.~10 regimes share RRG graph banks but use independent epidemic realizations.

Figure~4B includes 40 additional topology--transmission conditions in $4\leq\beta_N\leq10$ and extends through $\beta_N=15$; the broader response series extends through 40. Figure~11 uses 13 measured transmission values from 1.01 to 20 and has a separate size comparison at $N=33{,}120$.

Some map cells received additional realizations; the retained intervals do not adjust for that selection. Additional designs and available recording metadata are retained with the accompanying data and technical manual.

\subsection{Uncertainty and transmission landmarks}
Intervals are pointwise 95\% intervals, without simultaneous coverage across networks or parameter values. In main Figs.~3A,B and 10, probability intervals condition on the observed graphs: spatial and well-mixed proportions use exact binomial intervals, while RRG bounds allow unequal graph-specific probabilities.

Mean-response intervals resample epidemics on the fixed spatial graph, or graphs followed by epidemics within RRGs. Figure~4 retains archived intervals. Its 40 added duration conditions use 5,000 bootstrap resamples, while its well-mixed reference uses a normal approximation. For some archived intervals, the full resampling procedure has not been recovered.

Paired contrasts in Fig.~9 and Fig.~\ref{fig:supp_full_intervention_matrix} resample matched pairs, with graph-level resampling for RRGs. Figure~11 uses 5,000 hierarchical resamples. Shared RRG3/RRG4 references make some spatial contrasts dependent, and graph banks recur across transmission values. Single-introduction intervals are specified with their figures.

Figure~7 interpolates establishment crossings from monotone probability estimates. Width intervals use resamples with both endpoint crossings; they therefore condition on observing the crossover within the measured window. Near $N=2^{19}$, 2,000 valid resamples are used. At the smallest size, valid fractions were 130/200 for RRG3 and 126/200 for triangular lattices; the historical and extended-size procedures are distinguished in the manual. The separate Fig.~7A ordering is retained when the reach cutoff varies from 4.5\% to 6\%, wherever crossings are observed.

The five landmarks in Fig.~8 use separate ensembles near $N=2^{15}$. Establishment and the event $\max_t I(t)\geq I^\star$ each locate a first interpolated 50\%-of-realizations crossing. We average over all epidemics at each transmission value, then maximize mean duration over $4\leq\beta_N\leq10$. Over $8\leq\beta_N\leq40$ we minimize mean reach and maximize mean time-averaged protection. Ties select the smallest transmission value. The RRG6 reach minimum is sensitive to the lower boundary. The accompanying data give location intervals, some of which extend beyond the plotted limit of 20.

\subsection{Peak detection and its sensitivity}
For main Fig.~10, infected counts are recorded every 0.25 time units; the final irregular-time extinction record is omitted. Centered moving averages use windows of 5, 9 and 17 samples, with zero padding at both boundaries. For each smoothed history, prominence thresholds are 0.05, 0.10 and 0.20 times its maximum, and minimum peak separations are 12, 24 and 40 samples. Peaks must also have height at least $\max(1,NI^\star)$ and prominence at least one infected individual.

Each history gives 27 counts, one for each combination of window, prominence and separation. We take the sixth-smallest count, capped at eight, as $n_p$. At least 22 combinations must then yield $n_p$ or more peaks. The epidemic history is the sampling unit.

Replacing zero padding by endpoint-value padding changes the number of peaks assigned to 479 of the 1,152 histories. A changed count can still leave a history above the same threshold. In regime A the number reaching two peaks on RRG3 falls from 47/64 to 1/64. For four peaks the RRG4 count falls from 42/64 to 16/64, while the RRG6 count stays at 56/64. In regime B the second-peak count is 57/64 on the triangular lattice and 20/64 on RRG6 with either convention. The data include both classifications of the same histories.

The maps retain their archived peak counts and recording protocol. Their summary tables do not specify every detector setting, so they are not treated as measurements under the Fig.~10 protocol. The selected adaptive RRG4 history in Fig.~2 has at least four peaks under all 27 settings, versus one for its fixed-strategy counterpart. In a separate sample with strategies fixed, none of the 288 outbreaks had a second robust peak.

\section{Recurrence beyond the second peak}
\label{sec:recurrence}
\begin{figure}[pos=!htbp]
\centering
\includegraphics[width=0.98\textwidth]{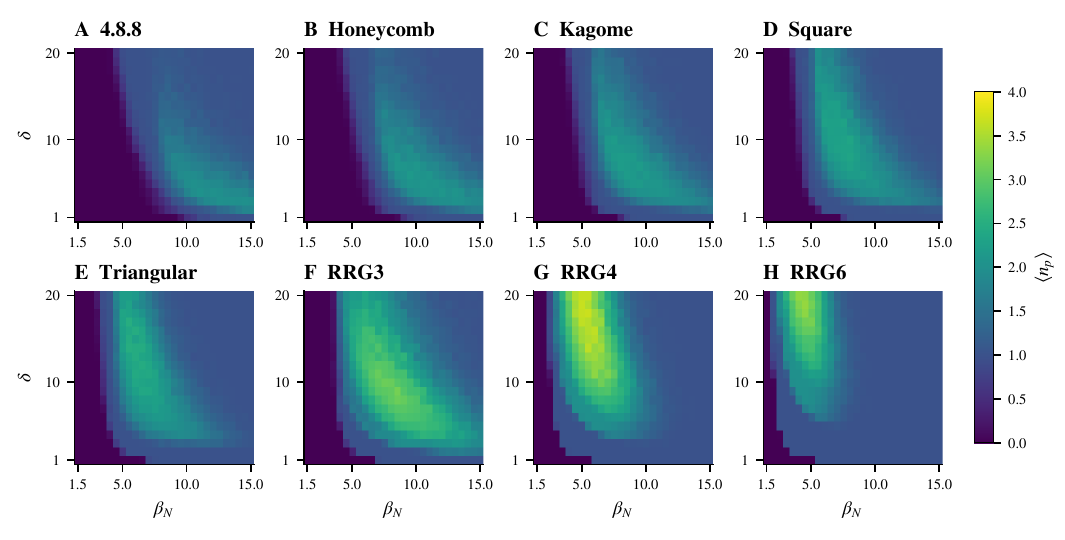}
\caption{Mean robust infection-peak count on the grid of main Figs.~5--6, near $N=2^{14}$. Panel labels identify the eight networks. The common scale is 0--4; cells are shown without interpolation. This count complements, rather than duplicates, the probability of at least two peaks.}
\label{fig:supp_meanpeaks}
\end{figure}

A network can have a broad region of recurrence even when few epidemics develop a long sequence of waves. Main Fig.~6 measures the probability of a second peak. On the same measured parameter grid, Fig.~\ref{fig:supp_meanpeaks} gives the mean peak count. RRG3 shows recurrence across a broad region, while RRG4 and RRG6 have more concentrated regions with high mean counts.
\FloatBarrier

\begin{figure}[pos=!htbp]
\centering
\includegraphics[width=0.98\textwidth]{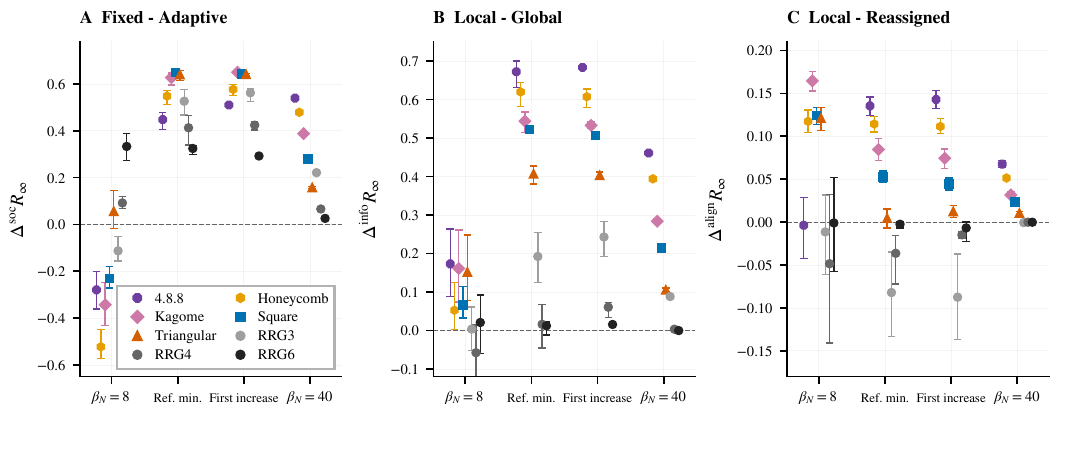}
\caption{Effects of adaptation and information on mean reach at $\delta=10$. The four settings are $\beta_N=8$, each network's adaptive global-information reference minimum, its first subsequent mean increase and $\beta_N=40$. A, fixed minus adaptive; B, local minus global; C, local minus reassigned. Symbols identify networks; positive values indicate greater reach in the first condition. Bars use paired-bootstrap intervals.}
\label{fig:supp_full_intervention_matrix}
\end{figure}

\begin{samepage}
\section{Behavioral and information controls}
\label{sec:controls}
The influence of imitation and risk information can change across the nonmonotonic reach curve. Figure~\ref{fig:supp_full_intervention_matrix} extends main Fig.~9 by comparing treatments at four positions on each network's adaptive global-information curve, using mean reach over all epidemics. Two comparisons use common transmission values, $\beta_N=8$ and 40. The others use the minimum over $8\leq\beta_N\leq40$ and the first subsequent increase in the mean. The criterion for selecting that increase uses the mean curve alone. Within each comparison, treatments use the same transmission value.

\end{samepage}

A positive fixed-minus-adaptive contrast means imitation reduces mean reach. A positive local-minus-reassigned contrast means reassignment reduces it. At $\beta_N=8$ and $\delta=10$, mean reach with strategies fixed is 82.3\% on RRG4 and 90.1\% on RRG6. With imitation enabled, mean reach falls to 73.1\% on RRG4 and 56.8\% on RRG6. These observed means use 32 matched pairs per degree on eight graphs. The reversal across degrees describes the ordering of these sample means. The intervals in panel A of Fig.~\ref{fig:supp_full_intervention_matrix} quantify the fixed-minus-adaptive difference within each network. The main response curves use the same graph banks and a separate sample of 128 realizations. Comparing the two arms at fixed transmission addresses a different question from following the adaptive curves as transmission changes.
\FloatBarrier

\section{Population size and sampling limitations}
\label{sec:size}
The fall and subsequent rise in mean reach persist over the additional sizes examined, while their positions and amplitudes shift. The smaller RRG4--RRG6 gap observed at $N=2^{17}$ is measured from 32 realizations on four graphs per degree and does not establish equivalence. A separate size comparison accompanying Fig.~11 uses 256 realizations and 16 RRG graphs at each of $N=33{,}120$ and 66,240. Spatial torus aspect ratios differ between sizes. Neither comparison establishes size-independent contrast magnitudes or sign-change locations.

Additional, smaller ensembles also yield quantitative differences at selected conditions still used in the main response curves and maps: square-lattice reach at $\beta_N=14$, and second-peak frequencies on the square lattice at $(6,16)$ and RRG4 at $(8,10)$. Those checks use different sampling, including fewer RRG graphs, and are retained separately from the primary samples. A follow-up collected after observing the square-lattice difference is also kept separate. The ensembles for main Figs.~10 and 11 are separate and do not resolve these comparisons. Their detailed values and the historical checks are recorded in the accompanying technical documentation.

\section{Sensitivity to a single introduction}
\label{sec:single_intro}
\begin{figure}[pos=!htbp]
\centering
\includegraphics[width=0.99\textwidth]{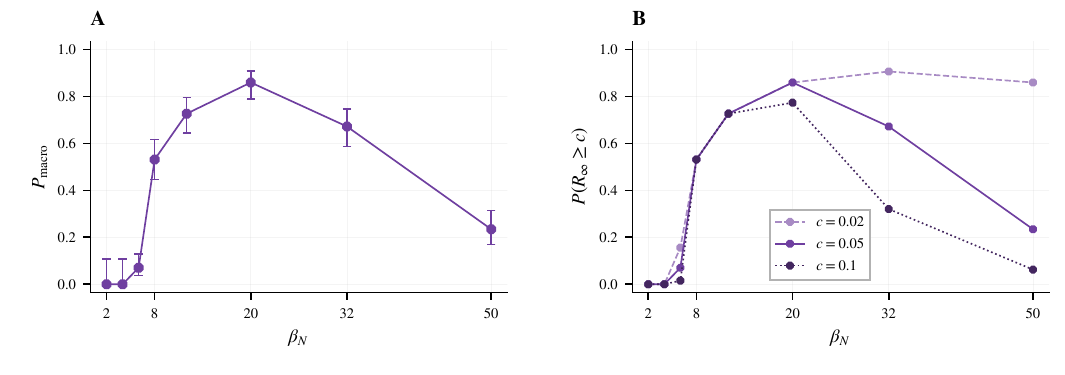}
\caption{One initial infection on a 4.8.8 lattice ($N=33{,}120$, $\delta=10$, $q_0=0.5$, global information). A, $P(R_\infty\geq0.05)$ with Wilson intervals; B, the same realizations classified at three reach cutoffs. There are 32 realizations at $\beta_N=2,4$ and 128 at each remaining measured value.}
\label{fig:supp_i1_single_seed}
\end{figure}

The main initialization infects 1\% of the population. Here each epidemic starts with one infected individual. On one periodic 4.8.8 graph we reclassify the same 832 epidemics at 2\%, 5\% and 10\% final reach (Fig.~\ref{fig:supp_i1_single_seed}). The apparent high-transmission decline at the 5\% cutoff depends on which cutoff is used. All 832 epidemics were followed to extinction.

\begin{figure}[pos=!htbp]
\centering
\includegraphics[width=0.99\textwidth]{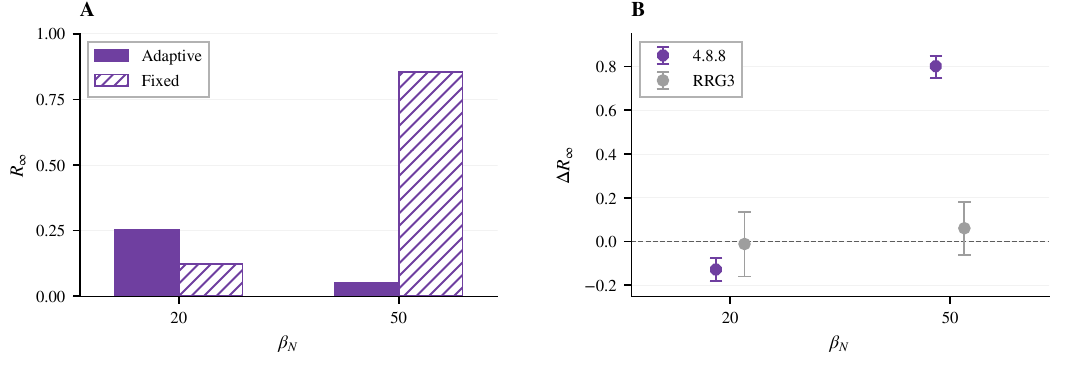}
\caption{Adaptation after one initial infection, with $\delta=10$, $q_0=0.5$ and global information. A, mean reach with adaptive or fixed strategies on 4.8.8; B, fixed minus adaptive reach on 4.8.8 and RRG3. Each transmission uses 96 matched pairs on the fixed 4.8.8 graph and 16 pairs on each of four RRG3 graphs ($N=32{,}768$). Intervals resample pairs, with exploratory graph-first resampling for RRG3.}
\label{fig:supp_i1_behavior_architecture}
\end{figure}

With one initial infection on 4.8.8, imitation increases mean reach at $\beta_N=20$ and reduces it at 50 (Fig.~\ref{fig:supp_i1_behavior_architecture}). The RRG3 pilot uses four graphs. Their estimates have mixed signs and the ensemble intervals include zero. The evidence for a change with imitation under this initialization is therefore clearest on the 4.8.8 lattice.
\FloatBarrier

\section{Geometry across transmission and perceived risk}
\label{sec:geometry_contrast_atlas}
\begin{figure}[pos=!htbp]
\centering
\includegraphics[width=0.99\textwidth]{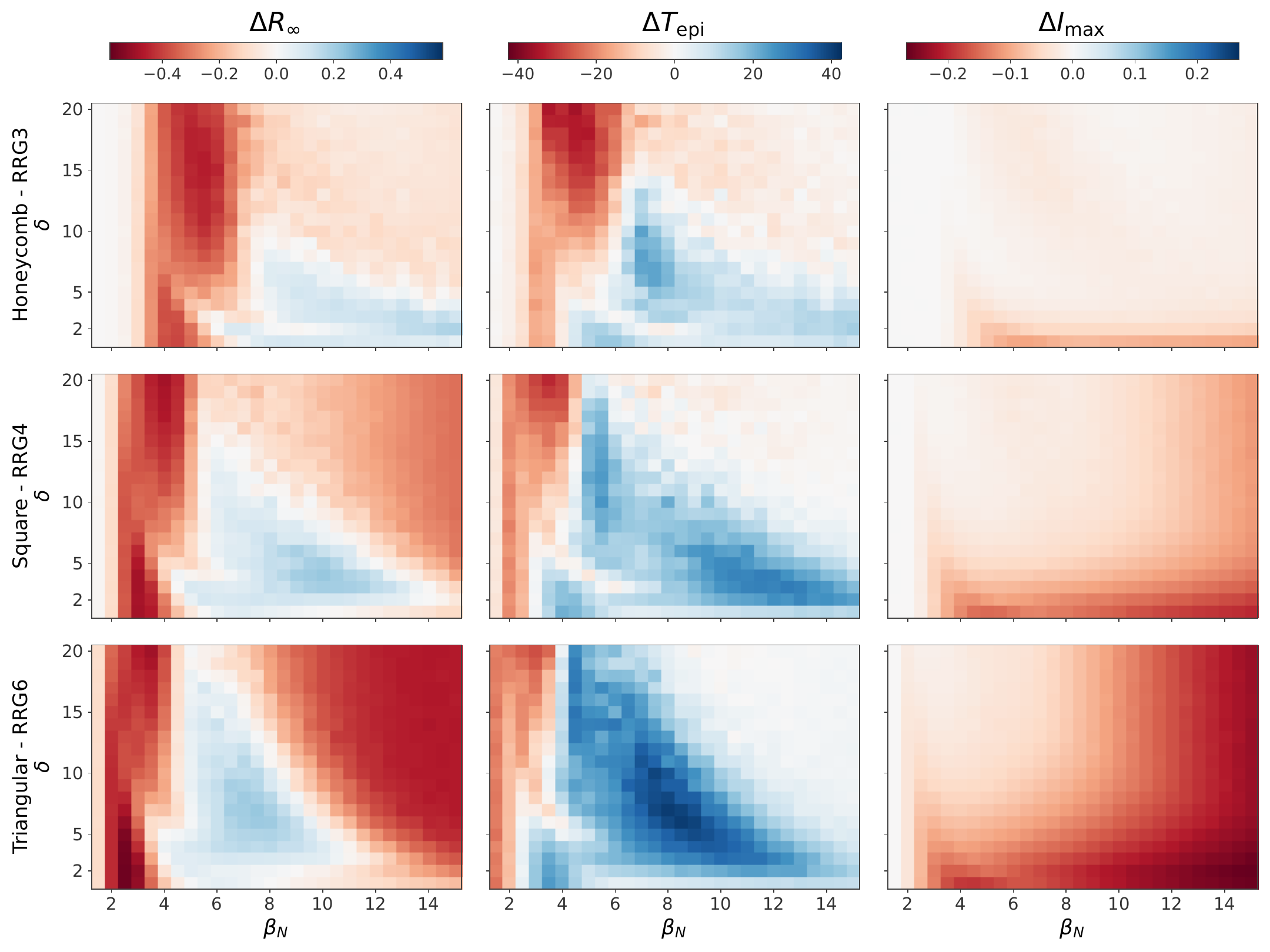}
\caption{Spatial-minus-RRG differences in mean reach, duration and peak prevalence near $N=2^{14}$. Rows compare honeycomb--RRG3, square--RRG4 and triangular--RRG6. Blue indicates larger spatial means, red larger RRG means and white near zero. The measured grid has 28 transmission values from 1.5 to 15 and 20 risk values from 1 to 20. Each network contributes 128 or 256 epidemics per cell, with 16 equally weighted RRG graphs. Colors indicate mean differences, not significance.}
\label{fig:supp_geometry_contrasts}
\end{figure}

Contact geometry can affect the number ultimately infected and the number infected at once in opposite ways. Figure~\ref{fig:supp_geometry_contrasts} compares three lattice--RRG pairs of equal degree across the measured transmission and perceived-risk plane. In parts of that plane, a larger mean reach on a lattice coincides with a longer mean duration and a smaller mean peak. The maps display mean differences at each cell.

The triangular lattice and RRG6 illustrate this separation at $(\beta_N,\delta)=(6,8)$. Both have degree six and $N=16{,}384$. Mean reach is 83.6\% on the lattice and 70.6\% on RRG6. The corresponding mean times to extinction are 63.9 and 39.8 in units of $\gamma^{-1}$, and mean peak prevalences are 4.62\% and 11.87\%. The longer epidemic on the lattice therefore reaches more people while its mean peak is less than half that on the random graph. Each mean uses 256 histories. RRG6 contributes 16 histories from each of 16 equally weighted graphs.
\FloatBarrier